\documentclass[aps,prl,reprint,superscriptaddress]{revtex4-2}

\usepackage{orcidlink}

\usepackage{graphicx}   
\usepackage{dcolumn}   
\usepackage{bm}        
\usepackage{mathtools}
\usepackage{mathrsfs}
\usepackage[mathlines]{lineno}

\usepackage{hyperref}  

\newcommand{\unit}[1]{\hbox{$\,\mathrm{#1}$}}
\newcommand{\degrees}{\hbox{${}^\circ$}}

\usepackage{color}

\usepackage{comment}

\usepackage{titlesec}

\titleformat{\section}[runin]
  {\normalfont\itshape} 
  {\thesection.}         
  {0.5em}                
  {}                     
  [.\textemdash\ ]        

\titlespacing*{\section}
  {0pt}{3.25ex plus 1ex minus .2ex}{0em}

\begin{document}

\title{Search for dark matter gamma-ray line-like and box-like spectral features in the Milky Way halo using 17 Years of Fermi-LAT data}

\author{A.~Acharyya\,\orcidlink{0000-0002-2028-9230}}
\affiliation{Center for Cosmology and Particle Physics Phenomenology, University of Southern Denmark, Campusvej 55, DK-5230 Odense M, Denmark}
\author{M.~Ajello\,\orcidlink{0000-0002-6584-1703}}
\affiliation{Department of Physics and Astronomy, Clemson University, Kinard Lab of Physics, Clemson, SC 29634-0978, USA}
\author{E.~Aviano\,\orcidlink{0009-0001-2927-8968}}
\affiliation{Istituto Nazionale di Fisica Nucleare, Sezione di Trieste, I-34127 Trieste, Italy}
\affiliation{Dipartimento di Fisica, Universit\`a di Trieste, I-34127 Trieste, Italy}
\author{L.~Baldini\,\orcidlink{0000-0002-9785-7726}}
\affiliation{Istituto Nazionale di Fisica Nucleare, Sezione di Pisa, I-56127 Pisa, Italy}
\affiliation{Universit\`a di Pisa, Dipartimento di Fisica E. Fermi, I-56127 Pisa, Italy}
\author{C.~Bartolini\,\orcidlink{0000-0001-7233-9546}}
\affiliation{INAF Istituto di Radioastronomia, I-40129 Bologna, Italy}
\author{R.~Bellazzini\,\orcidlink{0000-0002-2469-7063}}
\affiliation{Istituto Nazionale di Fisica Nucleare, Sezione di Pisa, I-56127 Pisa, Italy}
\author{E.~Bissaldi\,\orcidlink{0000-0001-9935-8106}}
\affiliation{Istituto Nazionale di Fisica Nucleare, Sezione di Bari, I-70126 Bari, Italy}
\affiliation{Dipartimento di Fisica ``M. Merlin" dell'Universit\`a e del Politecnico di Bari, via Amendola 173, I-70126 Bari, Italy}
\author{R.~Bonino\,\orcidlink{0000-0002-4264-1215}}
\affiliation{Istituto Nazionale di Fisica Nucleare, Sezione di Torino, I-10125 Torino, Italy}
\affiliation{Dipartimento di Fisica, Universit\`a degli Studi di Torino, I-10125 Torino, Italy}
\author{P.~Bruel\,\orcidlink{0000-0002-9032-7941}}
\affiliation{Laboratoire Leprince-Ringuet, CNRS/IN2P3, \'Ecole polytechnique, Institut Polytechnique de Paris, 91120 Palaiseau, France}
\author{R.~A.~Cameron\,\orcidlink{0000-0003-0942-2747}}
\affiliation{W. W. Hansen Experimental Physics Laboratory, Kavli Institute for Particle Astrophysics and Cosmology, Department of Physics and SLAC National Accelerator Laboratory, Stanford University, Stanford, CA 94305, USA}
\author{S.~Capecchiacci}
\affiliation{Institute of Astrophysics, Foundation for Research and Technology-Hellas, Heraklion, GR-70013, Greece}
\author{P.~A.~Caraveo\,\orcidlink{0000-0003-2478-8018}}
\affiliation{INAF-Istituto di Astrofisica Spaziale e Fisica Cosmica Milano, via E. Bassini 15, I-20133 Milano, Italy}
\author{F.~Casaburo\,\orcidlink{0000-0002-2260-9322}}
\affiliation{Istituto Nazionale di Fisica Nucleare, Sezione di Roma ``Tor Vergata", I-00133 Roma, Italy}
\affiliation{Space Science Data Center - Agenzia Spaziale Italiana, Via del Politecnico, snc, I-00133, Roma, Italy}
\affiliation{Dipartimento di Fisica, Universit\`a La Sapienza, Piazzale A. Moro, 2, I-00185 Roma, Italy}
\author{F.~Casini\,\orcidlink{0009-0004-6578-1992}}
\affiliation{Istituto Nazionale di Fisica Nucleare, Sezione di Perugia, I-06123 Perugia, Italy}
\affiliation{Dipartimento di Fisica, Universit\`a degli Studi di Perugia, I-06123 Perugia, Italy}
\author{E.~Cavazzuti\,\orcidlink{0000-0001-7150-9638}}
\affiliation{Italian Space Agency, Via del Politecnico snc, 00133 Roma, Italy}
\author{S.~Ciprini\,\orcidlink{0000-0002-0712-2479}}
\affiliation{Istituto Nazionale di Fisica Nucleare, Sezione di Roma ``Tor Vergata", I-00133 Roma, Italy}
\affiliation{Space Science Data Center - Agenzia Spaziale Italiana, Via del Politecnico, snc, I-00133, Roma, Italy}
\author{G.~Cozzolongo\,\orcidlink{0009-0001-3324-0292}}
\affiliation{Friedrich-Alexander Universit\"at Erlangen-N\"urnberg, Erlangen Centre for Astroparticle Physics, Erwin-Rommel-Str. 1, 91058 Erlangen, Germany}
\affiliation{Friedrich-Alexander-Universit\"at, Erlangen-N\"urnberg, Schlossplatz 4, 91054 Erlangen, Germany}
\author{P.~Cristarella~Orestano\,\orcidlink{0000-0003-3219-608X}}
\affiliation{Istituto Nazionale di Fisica Nucleare, Sezione di Perugia, I-06123 Perugia, Italy}
\affiliation{Dipartimento di Fisica, Universit\`a degli Studi di Perugia, I-06123 Perugia, Italy}
\author{F.~Cuna\,\orcidlink{0000-0003-3414-9092}}
\affiliation{Istituto Nazionale di Fisica Nucleare, Sezione di Bari, I-70126 Bari, Italy}
\author{A.~Cuoco\,\orcidlink{0000-0003-1504-894X}}
\affiliation{Istituto Nazionale di Fisica Nucleare, Sezione di Torino, I-10125 Torino, Italy}
\affiliation{Dipartimento di Fisica, Universit\`a degli Studi di Torino, I-10125 Torino, Italy}
\author{S.~Cutini\,\orcidlink{0000-0002-1271-2924}}
\affiliation{Istituto Nazionale di Fisica Nucleare, Sezione di Perugia, I-06123 Perugia, Italy}
\author{F.~D'Ammando\,\orcidlink{0000-0001-7618-7527}}
\affiliation{INAF Istituto di Radioastronomia, I-40129 Bologna, Italy}
\author{P.~de~la~Torre~Luque\,\orcidlink{0000-0002-4150-2539}}
\affiliation{Instituto de F\'isica Te\'orica UAM/CSIC, Universidad Aut\'onoma de Madrid, E-28049 Madrid, Spain}
\author{D.~Depalo\,\orcidlink{0000-0001-6690-7789}}
\affiliation{Istituto Nazionale di Fisica Nucleare, Sezione di Bari, I-70126 Bari, Italy}
\affiliation{Dipartimento di Fisica ``M. Merlin" dell'Universit\`a e del Politecnico di Bari, via Amendola 173, I-70126 Bari, Italy}
\author{N.~Di~Lalla\,\orcidlink{0000-0002-7574-1298}}
\affiliation{W. W. Hansen Experimental Physics Laboratory, Kavli Institute for Particle Astrophysics and Cosmology, Department of Physics and SLAC National Accelerator Laboratory, Stanford University, Stanford, CA 94305, USA}
\author{A.~Dinesh}
\affiliation{IPARCOS and Department of EMFTEL, Universidad Complutense de Madrid, E-28040 Madrid, Spain}
\author{L.~Di~Venere\,\orcidlink{0000-0003-0703-824X}}
\affiliation{Istituto Nazionale di Fisica Nucleare, Sezione di Bari, I-70126 Bari, Italy}
\author{A.~Dom\'inguez\,\orcidlink{0000-0002-3433-4610}}
\affiliation{IPARCOS and Department of EMFTEL, Universidad Complutense de Madrid, E-28040 Madrid, Spain}
\author{D.~Elenterio\, \orcidlink{0009-0003-0877-0632}}
\affiliation{Istituto Nazionale di Fisica Nucleare, Sezione di Bari, I-70126 Bari, Italy}
\affiliation{Dipartimento di Fisica ``M. Merlin" dell'Universit\`a e del Politecnico di Bari, via Amendola 173, I-70126 Bari, Italy}
\author{Y.~Fukazawa\,\orcidlink{0000-0002-0921-8837}}
\affiliation{Department of Physical Sciences, Hiroshima University, Higashi-Hiroshima, Hiroshima 739-8526, Japan}
\author{P.~Fusco\,\orcidlink{0000-0002-9383-2425}}
\affiliation{Istituto Nazionale di Fisica Nucleare, Sezione di Bari, I-70126 Bari, Italy}
\affiliation{Dipartimento di Fisica ``M. Merlin" dell'Universit\`a e del Politecnico di Bari, via Amendola 173, I-70126 Bari, Italy}
\author{F.~Gargano\,\orcidlink{0000-0002-5055-6395}}
\affiliation{Istituto Nazionale di Fisica Nucleare, Sezione di Bari, I-70126 Bari, Italy}
\author{C.~Gasbarra\,\orcidlink{0000-0001-8335-9614}}
\affiliation{Istituto Nazionale di Fisica Nucleare, Sezione di Roma ``Tor Vergata", I-00133 Roma, Italy}
\affiliation{Dipartimento di Fisica, Universit\`a di Roma ``Tor Vergata", I-00133 Roma, Italy}
\author{D.~Gasparrini\,\orcidlink{0000-0002-5064-9495}}
\affiliation{Istituto Nazionale di Fisica Nucleare, Sezione di Roma ``Tor Vergata", I-00133 Roma, Italy}
\affiliation{Space Science Data Center - Agenzia Spaziale Italiana, Via del Politecnico, snc, I-00133, Roma, Italy}
\author{S.~Germani\,\orcidlink{0000-0002-2233-6811}}
\affiliation{Istituto Nazionale di Fisica Nucleare, Sezione di Perugia, I-06123 Perugia, Italy}
\affiliation{Dipartimento di Fisica e Geologia, Universit\`a degli Studi di Perugia, via Pascoli snc, I-06123 Perugia, Italy}
\author{F.~Giacchino\,\orcidlink{0000-0002-0247-6884}}
\affiliation{Istituto Nazionale di Fisica Nucleare, Sezione di Roma ``Tor Vergata", I-00133 Roma, Italy}
\affiliation{Department of Fundamental Physics, University of Salamanca, Plaza de la Merced s/n, E-37008 Salamanca, Spain}
\author{N.~Giglietto\,\orcidlink{0000-0002-9021-2888}}
\affiliation{Istituto Nazionale di Fisica Nucleare, Sezione di Bari, I-70126 Bari, Italy}
\affiliation{Dipartimento di Fisica ``M. Merlin" dell'Universit\`a e del Politecnico di Bari, via Amendola 173, I-70126 Bari, Italy}
\author{M.~Giliberti\,\orcidlink{0009-0007-2835-2963}}
\email{Mario.Giliberti@ba.infn.it}
\affiliation{Istituto Nazionale di Fisica Nucleare, Sezione di Bari, I-70126 Bari, Italy}
\affiliation{Dipartimento di Fisica ``M. Merlin" dell'Universit\`a e del Politecnico di Bari, via Amendola 173, I-70126 Bari, Italy}
\author{F.~Giordano\,\orcidlink{0000-0002-8651-2394}}
\affiliation{Istituto Nazionale di Fisica Nucleare, Sezione di Bari, I-70126 Bari, Italy}
\affiliation{Dipartimento di Fisica ``M. Merlin" dell'Universit\`a e del Politecnico di Bari, via Amendola 173, I-70126 Bari, Italy}
\author{S.~Guiriec\,\orcidlink{0000-0001-5780-8770}}
\affiliation{The George Washington University, Department of Physics, 725 21st St, NW, Washington, DC 20052, USA}
\affiliation{Astrophysics Science Division, NASA Goddard Space Flight Center, Greenbelt, MD 20771, USA}
\author{R.~Gupta\,\orcidlink{0000-0003-4905-7801}}
\affiliation{Astrophysics Science Division, NASA Goddard Space Flight Center, Greenbelt, MD 20771, USA}
\author{E.~Hays\,\orcidlink{0000-0002-8172-593X}}
\affiliation{Astrophysics Science Division, NASA Goddard Space Flight Center, Greenbelt, MD 20771, USA}
\author{J.W.~Hewitt\,\orcidlink{0000-0002-4064-6346}}
\affiliation{University of North Florida, Department of Physics, 1 UNF Drive, Jacksonville, FL 32224 , USA}
\author{A.~Holzmann~Airasca\,\orcidlink{0009-0007-8169-4719}}
\affiliation{Istituto Nazionale di Fisica Nucleare, Sezione di Bari, I-70126 Bari, Italy}
\affiliation{Universit\`a degli studi di Trento, via Calepina 14, 38122 Trento, Italy}
\author{D.~Horan\,\orcidlink{0000-0001-5574-2579}}
\affiliation{Laboratoire Leprince-Ringuet, CNRS/IN2P3, \'Ecole polytechnique, Institut Polytechnique de Paris, 91120 Palaiseau, France}
\author{M.~Kuss\,\orcidlink{0000-0003-1212-9998}}
\affiliation{Istituto Nazionale di Fisica Nucleare, Sezione di Pisa, I-56127 Pisa, Italy}
\author{D.A.~Langis\,\orcidlink{0009-0003-9365-9073}}
\affiliation{Institute of Astrophysics, Foundation for Research and Technology-Hellas, Heraklion, GR-70013, Greece}
\author{A.~Laviron\,\orcidlink{0000-0003-1521-7950}}
\affiliation{Astrophysics Science Division, NASA Goddard Space Flight Center, Greenbelt, MD 20771, USA}
\affiliation{NASA Postdoctoral Program Fellow, USA}
\author{T.~Lewis\,\orcidlink{0000-0002-9854-1432}}
\affiliation{Department of Physics \& Earth, Planetary, and Space Science Institute, Michigan Technological University, Houghton, MI 49931, USA}
\author{A.~Liguori\,\orcidlink{0009-0001-4240-6362}}
\affiliation{Istituto Nazionale di Fisica Nucleare, Sezione di Bari, I-70126 Bari, Italy}
\affiliation{Dipartimento di Fisica ``M. Merlin" dell'Universit\`a e del Politecnico di Bari, via Amendola 173, I-70126 Bari, Italy}
\author{J.~Li\,\orcidlink{0000-0003-1720-9727}}
\affiliation{Department of Astronomy, University of Science and Technology of China, Hefei 230026, China}
\affiliation{School of Astronomy and Space Science, University of Science and Technology of China, Hefei 230026, China}
\author{I.~Liodakis\,\orcidlink{0000-0001-9200-4006}}
\affiliation{Institute of Astrophysics, Foundation for Research and Technology-Hellas, Heraklion, GR-70013, Greece}
\author{P.~Loizzo\,\orcidlink{0000-0002-2404-760X}}
\affiliation{Istituto Nazionale di Fisica Nucleare, Sezione di Bari, I-70126 Bari, Italy}
\affiliation{Universit\`a degli studi di Trento, via Calepina 14, 38122 Trento, Italy}
\author{F.~Longo\,\orcidlink{0000-0003-2501-2270}}
\affiliation{Istituto Nazionale di Fisica Nucleare, Sezione di Trieste, I-34127 Trieste, Italy}
\affiliation{Dipartimento di Fisica, Universit\`a di Trieste, I-34127 Trieste, Italy}
\author{F.~Loparco\,\orcidlink{0000-0002-1173-5673}}
\email{Francesco.Loparco@ba.infn.it}
\affiliation{Istituto Nazionale di Fisica Nucleare, Sezione di Bari, I-70126 Bari, Italy}
\affiliation{Dipartimento di Fisica ``M. Merlin" dell'Universit\`a e del Politecnico di Bari, via Amendola 173, I-70126 Bari, Italy}
\author{S.~L\'opez-P\'erez\,\orcidlink{0000-0002-2887-4776}}
\affiliation{Laboratoire Leprince-Ringuet, CNRS/IN2P3, \'Ecole polytechnique, Institut Polytechnique de Paris, 91120 Palaiseau, France}
\author{L.~Lorusso\,\orcidlink{0000-0002-2549-4401}}
\affiliation{Istituto Nazionale di Fisica Nucleare, Sezione di Bari, I-70126 Bari, Italy}
\affiliation{Dipartimento di Fisica ``M. Merlin" dell'Universit\`a e del Politecnico di Bari, via Amendola 173, I-70126 Bari, Italy}
\author{M.~N.~Lovellette\,\orcidlink{0000-0002-0332-5113}}
\affiliation{The Aerospace Corporation, 14745 Lee Rd, Chantilly, VA 20151, USA}
\author{P.~Lubrano\,\orcidlink{0000-0003-0221-4806}}
\affiliation{Istituto Nazionale di Fisica Nucleare, Sezione di Perugia, I-06123 Perugia, Italy}
\author{S.~Maldera\,\orcidlink{0000-0002-0698-4421}}
\affiliation{Istituto Nazionale di Fisica Nucleare, Sezione di Torino, I-10125 Torino, Italy}
\author{G.~Mart\'i-Devesa\,\orcidlink{0000-0003-0766-6473}}
\affiliation{Institute of Space Sciences (ICE, CSIC), Campus UAB, Carrer de Can Magrans s/n, E-08193 Barcelona, Spain}
\author{R.~Martinelli\,\orcidlink{0009-0004-0133-7227}}
\affiliation{Istituto Nazionale di Fisica Nucleare, Sezione di Trieste, I-34127 Trieste, Italy}
\affiliation{Dipartimento di Fisica, Universit\`a di Trieste, I-34127 Trieste, Italy}
\author{M.~N.~Mazziotta\,\orcidlink{0000-0001-9325-4672}}
\email{mazziotta@ba.infn.it}
\affiliation{Istituto Nazionale di Fisica Nucleare, Sezione di Bari, I-70126 Bari, Italy}
\author{M.~Michailidis\,\orcidlink{0009-0008-3653-1109}}
\affiliation{W. W. Hansen Experimental Physics Laboratory, Kavli Institute for Particle Astrophysics and Cosmology, Department of Physics and SLAC National Accelerator Laboratory, Stanford University, Stanford, CA 94305, USA}
\author{P.~F.~Michelson\,\orcidlink{0000-0002-1321-5620}}
\affiliation{W. W. Hansen Experimental Physics Laboratory, Kavli Institute for Particle Astrophysics and Cosmology, Department of Physics and SLAC National Accelerator Laboratory, Stanford University, Stanford, CA 94305, USA}
\author{T.~Mizuno\,\orcidlink{0000-0001-7263-0296}}
\affiliation{Hiroshima Astrophysical Science Center, Hiroshima University, Higashi-Hiroshima, Hiroshima 739-8526, Japan}
\author{P.~Monti-Guarnieri\,\orcidlink{0000-0002-1434-1282}}
\affiliation{Istituto Nazionale di Fisica Nucleare, Sezione di Trieste, I-34127 Trieste, Italy}
\affiliation{Dipartimento di Fisica, Universit\`a di Trieste, I-34127 Trieste, Italy}
\author{M.~E.~Monzani\,\orcidlink{0000-0002-8254-5308}}
\affiliation{W. W. Hansen Experimental Physics Laboratory, Kavli Institute for Particle Astrophysics and Cosmology, Department of Physics and SLAC National Accelerator Laboratory, Stanford University, Stanford, CA 94305, USA}
\affiliation{Vatican Observatory, Castel Gandolfo, V-00120, Vatican City State}
\author{A.~Morselli\,\orcidlink{0000-0002-7704-9553}}
\affiliation{Istituto Nazionale di Fisica Nucleare, Sezione di Roma ``Tor Vergata", I-00133 Roma, Italy}
\author{N.~Omodei\,\orcidlink{0000-0002-5448-7577}}
\affiliation{W. W. Hansen Experimental Physics Laboratory, Kavli Institute for Particle Astrophysics and Cosmology, Department of Physics and SLAC National Accelerator Laboratory, Stanford University, Stanford, CA 94305, USA}
\author{M.~Orienti\,\orcidlink{0000-0003-4470-7094}}
\affiliation{INAF Istituto di Radioastronomia, I-40129 Bologna, Italy}
\author{J.~F.~Ormes\,\orcidlink{0000-0002-7220-6409}}
\affiliation{Department of Physics and Astronomy, University of Denver, Denver, CO 80208, USA}
\author{G.~Panzarini\,\orcidlink{0000-0002-2586-1021}}
\affiliation{Istituto Nazionale di Fisica Nucleare, Sezione di Bari, I-70126 Bari, Italy}
\affiliation{Dipartimento di Fisica ``M. Merlin" dell'Universit\`a e del Politecnico di Bari, via Amendola 173, I-70126 Bari, Italy}
\author{M.~Persic\,\orcidlink{0000-0003-1853-4900}}
\affiliation{Istituto Nazionale di Fisica Nucleare, Sezione di Trieste, I-34127 Trieste, Italy}
\affiliation{INAF-Astronomical Observatory of Padova, Vicolo dell'Osservatorio 5, I-35122 Padova, Italy}
\author{M.~Pesce-Rollins\,\orcidlink{0000-0003-1790-8018}}
\affiliation{Istituto Nazionale di Fisica Nucleare, Sezione di Pisa, I-56127 Pisa, Italy}
\author{R.~Pillera\,\orcidlink{0000-0003-3808-963X}}
\affiliation{Istituto Nazionale di Fisica Nucleare, Sezione di Bari, I-70126 Bari, Italy}
\affiliation{Dipartimento di Fisica ``M. Merlin" dell'Universit\`a e del Politecnico di Bari, via Amendola 173, I-70126 Bari, Italy}
\author{G.~Principe\,\orcidlink{0000-0003-0406-7387}}
\affiliation{Istituto Nazionale di Fisica Nucleare, Sezione di Trieste, I-34127 Trieste, Italy}
\affiliation{Dipartimento di Fisica, Universit\`a di Trieste, I-34127 Trieste, Italy}
\affiliation{INAF Istituto di Radioastronomia, I-40129 Bologna, Italy}
\author{S.~Rain\`o\,\orcidlink{0000-0002-9181-0345}}
\affiliation{Istituto Nazionale di Fisica Nucleare, Sezione di Bari, I-70126 Bari, Italy}
\affiliation{Dipartimento di Fisica ``M. Merlin" dell'Universit\`a e del Politecnico di Bari, via Amendola 173, I-70126 Bari, Italy}
\author{B.~Rani\,\orcidlink{0000-0001-5711-084X}}
\affiliation{Astrophysics Science Division, NASA Goddard Space Flight Center, Greenbelt, MD 20771, USA}
\affiliation{Center for Space Science and Technology, University of Maryland Baltimore County, 1000 Hilltop Circle, Baltimore, MD 21250, USA}
\author{A.~Reimer\,\orcidlink{0000-0001-8604-7077}}
\affiliation{Institut f\"ur Astro- und Teilchenphysik, Leopold-Franzens-Universit\"at Innsbruck, A-6020 Innsbruck, Austria}
\author{O.~Reimer\,\orcidlink{0000-0001-6953-1385}}
\affiliation{Institut f\"ur Astro- und Teilchenphysik, Leopold-Franzens-Universit\"at Innsbruck, A-6020 Innsbruck, Austria}
\author{M.~S\'anchez-Conde\,\orcidlink{0000-0002-3849-9164}}
\affiliation{Instituto de F\'isica Te\'orica UAM/CSIC, Universidad Aut\'onoma de Madrid, E-28049 Madrid, Spain}
\affiliation{Departamento de F\'isica Te\'orica, Universidad Aut\'onoma de Madrid, 28049 Madrid, Spain}
\author{F.~Schiavone\,\orcidlink{0009-0003-5919-3329}}
\affiliation{Istituto Nazionale di Fisica Nucleare, Sezione di Bari, I-70126 Bari, Italy}
\author{D.~Serini\,\orcidlink{0000-0002-9754-6530}}
\affiliation{Istituto Nazionale di Fisica Nucleare, Sezione di Bari, I-70126 Bari, Italy}
\author{C.~Sgr\`o\,\orcidlink{0000-0001-5676-6214}}
\affiliation{Istituto Nazionale di Fisica Nucleare, Sezione di Pisa, I-56127 Pisa, Italy}
\author{E.~J.~Siskind\,\orcidlink{0000-0002-2872-2553}}
\affiliation{NYCB Real-Time Computing Inc., Lattingtown, NY 11560-1025, USA}
\author{G.~Spandre\,\orcidlink{0000-0003-0802-3453}}
\affiliation{Istituto Nazionale di Fisica Nucleare, Sezione di Pisa, I-56127 Pisa, Italy}
\author{P.~Spinelli\,\orcidlink{0000-0001-6688-8864}}
\affiliation{Istituto Nazionale di Fisica Nucleare, Sezione di Bari, I-70126 Bari, Italy}
\affiliation{Dipartimento di Fisica ``M. Merlin" dell'Universit\`a e del Politecnico di Bari, via Amendola 173, I-70126 Bari, Italy}
\author{D.~J.~Suson\,\orcidlink{0000-0003-2911-2025}}
\affiliation{Purdue University Northwest, Hammond, IN 46323, USA}
\author{H.~Tajima\,\orcidlink{0000-0002-1721-7252}}
\affiliation{Nagoya University, Institute for Space-Earth Environmental Research, Furo-cho, Chikusa-ku, Nagoya 464-8601, Japan}
\affiliation{Kobayashi-Maskawa Institute for the Origin of Particles and the Universe, Nagoya University, Furo-cho, Chikusa-ku, Nagoya, Japan}
\author{J.~B.~Thayer\,\orcidlink{0000-0002-9051-1677}}
\affiliation{W. W. Hansen Experimental Physics Laboratory, Kavli Institute for Particle Astrophysics and Cosmology, Department of Physics and SLAC National Accelerator Laboratory, Stanford University, Stanford, CA 94305, USA}
\author{D.~F.~Torres\,\orcidlink{0000-0002-1522-9065}}
\affiliation{Institute of Space Sciences (ICE, CSIC), Campus UAB, Carrer de Magrans s/n, E-08193 Barcelona, Spain and Institut d'Estudis Espacials de Catalunya (IEEC), E-08034 Barcelona, Spain and Instituci\'o Catalana de Recerca i Estudis Avan\c{c}ats (ICREA), E-08010 Barcelona, Spain}
\author{S.~Wagner\,\orcidlink{0000-0002-8423-6947}}
\affiliation{Institut de F\'isica d'Altes Energies (IFAE), Edifici Cn, Universitat Aut\`onoma de Barcelona (UAB), E-08193 Bellaterra (Barcelona), Spain}
\author{Q.~Yu}
\affiliation{Institut f\"ur Astro- und Teilchenphysik, Leopold-Franzens-Universit\"at Innsbruck, A-6020 Innsbruck, Austria}
\author{A.~Zaccaro\,\orcidlink{0009-0009-2644-8042}}
\affiliation{Dipartimento di Fisica ``M. Merlin" dell'Universit\`a e del Politecnico di Bari, via Amendola 173, I-70126 Bari, Italy}

\collaboration{The Fermi-LAT Collaboration 
}
\noaffiliation

\date{\today}

\begin{abstract}

We search for dark matter gamma-ray line-like and box-like spectral features in the Milky Way halo using 17 years of Fermi-LAT data in the energy range 1 GeV–1 TeV. Our likelihood analysis combines improved background modeling, control-region constraints on systematic uncertainties, and a detailed treatment of energy dispersion, substantially enhancing sensitivity to weak spectral features. No significant signal is found. We obtain the strongest Fermi-LAT constraints to date on dark matter annihilation or decay into monochromatic gamma rays, improving previous limits by up to two orders of magnitude below 10 GeV. We constrain annihilation cross sections down to $10^{-31} \unit{cm^{3}/s}$, well below the canonical thermal-relic value over a broad mass range, and dark matter decay lifetimes up to $10^{30} \unit{s}$. We also derive the first Fermi-LAT constraints on box-like features from the Milky Way halo, probing annihilation cross sections below the thermal-relic benchmark.
\end{abstract}

\maketitle

\section{\label{sec:introduction}Introduction}

Although the existence of dark matter (DM) is firmly established, its nature remains unknown. Cosmological observations indicate that about $80\%$ of the matter in the Universe is dark, corresponding to roughly $25\%$ of its total mass-energy content~\cite{ParticleDataGroup:2026aaa}. Weakly interacting massive particles (WIMPs), predicted in many extensions of the Standard Model, remain among the leading DM candidates~\cite{Roszkowski:2017nbc,fengdmreview}.
The Milky Way is thought to be embedded in a massive DM halo~\cite{Navarro:1996gj,Klypin:2001xu}.

Annihilations or decays of DM particles $\chi$ can produce distinctive gamma-ray spectral features. In particular, the process $\chi \chi \rightarrow \gamma X$, where $X$ is a neutral particle (i.e. a second photon), yields monochromatic photons with energy $E_{\gamma}=m_\chi(1-m^2_X/4m^2_\chi)$. For the process $\chi\rightarrow\gamma X$ the same expression holds, with the substitution $m_\chi\rightarrow m_\chi/2$. Since these channels arise only at higher order, they are typically characterized by small branching fractions. Alternatively, annihilation or decays into pairs of metastable scalar mediators $\phi$ ($\chi\chi \rightarrow \phi\phi$ or $\chi \rightarrow \phi\phi$), followed by the mediator decays $\phi \rightarrow\gamma \gamma$~\cite{Pospelov:2007mp}, would generate a box-like spectral feature. In the case of annihilation, the four photons produced in each event would have energies uniformly distributed between 
\begin{math}
E_{\pm} = m_\chi \left( 1 \pm \sqrt{1 - m_\phi^2/m^2_\chi} \right)/2 .
\end{math}

In this work we search for possible line-like and box-like gamma-ray spectral features of Galactic origin using the data collected by the Large Area Telescope (LAT)~\cite{Atwood_2009} onboard the Fermi Gamma-ray Space Telescope during its first seventeen years of operation. We update the results of our previous searches for spectral lines~\cite{PhysRevLett.104.091302,PhysRevD.86.022002,PhysRevD.88.082002,Albert_2014,Ackermann_2015} and, for the first time, present a search for Galactic box-like features, analogous to those previously performed for the Sun~\cite{mazziotta2020,Serini:2022aed} and for galaxy clusters~\cite{Shen_2021}.
Several independent searches for gamma-ray spectral features have also been performed using Fermi-LAT data (see, e.g., Refs.~\cite{Weniger:2012tx,Foster:2022nva,DeLaTorreLuque:2023fyg}). Although possible excesses have occasionally been reported, no statistically significant spectral feature attributable to DM interactions has been established so far.

To search for spectral features, the standard approach is to perform a maximum-likelihood fit in sliding energy windows, where the feature energy is fixed at the center of each window and the window size is chosen according to the instrument energy resolution. The feature is fitted on top of a smooth background model that accounts for diffuse and point-source emission.
Since the expected signal is weak, systematic uncertainties can either introduce spurious spectral features or mask genuine line-like or box-like signals. In this type of analysis, these uncertainties arise not only from instrumental effects, but also from assumptions about the background model and the choice of the size of the energy windows~\cite{Albert_2014}. The smooth component is often modeled with a simple power law, which may not adequately describe the intrinsic curvature of the Galactic diffuse emission, the dominant background component. 

We employ an analysis method that incorporates systematic uncertainties into the likelihood function for each energy window through a nuisance parameter that quantifies a possible line-like or box-like feature arising from imperfections in the background modeling. The nuisance parameter is constrained using auxiliary measurements obtained in a dedicated control region and is profiled simultaneously with the signal-strength parameter in a combined profile-likelihood fit~\cite{Mazziotta:2023rll,Giliberti:2025asp}.
In this analysis we also exploit the partitioning of the LAT photon data into four different event types, according to the quality of energy reconstruction. The analysis is first performed separately for each subsample corresponding to a given event type. The individual likelihood functions are then combined into a joint likelihood, which is used to derive the final results.
Finally, below $10\,\unit{GeV}$ we model the smooth spectral component with a log-parabola function (LP) to account for the curvature of the count distribution. These two novelties allow us to improve the sensitivity by more than an order of magnitude in the low-energy range. An extensive campaign of Monte Carlo simulations was carried out to validate the analysis framework and verify the reliability of the derived limits.

\section{Data selection and analysis}
\label{sec:data_meth}

The present analysis is based on Fermi-LAT data collected between August 4, 2008 and August 31, 2025. Using \texttt{Fermitools v2.2.0} ~\cite{fermitools}, we selected \texttt{Pass 8} \texttt{CLEAN} events~\cite{Pass8,bruel2018fermilatimprovedpass8event} in the energy range from $100\,\unit{MeV}$ to $2\,\unit{TeV}$, including both front- and back-converting photons. Events were required to pass the standard data-quality selections and to be recorded during nominal science operations outside the South Atlantic Anomaly. To reduce contamination from the Earth's limb, photons with zenith angles larger than $100\degrees$ were excluded. The corresponding exposure was calculated with {\tt gtltcube}.
Furthermore, to test the robustness of the analysis procedure, we have selected another sample of photons from the bright Earth's limb with zenith angles between $105\degrees$ and $115\degrees$. More details can be found in the Supplemental Material.

Following Refs.~\cite{PhysRevD.88.082002,Ackermann_2015}, we define five regions of interest (ROIs) centered on the Galactic Center with angular radii of $3\degrees$, $16\degrees$, $41\degrees$, $90\degrees$, and $180\degrees$ (R3, R16, R41, R90, and R180, respectively). For all ROIs except R3, the Galactic Plane region with $|b|<5\degrees$ and $|l|>6\degrees$ is masked and is used as a control region to constrain systematic uncertainties. The ROIs are optimized either for DM annihilation searches with different DM density profiles (contracted Navarro-Frenk-White for R3, Einasto for R16, Navarro-Frenk-White for R41, isothermal for R90) or for DM decay searches (R180)~\cite{PhysRevD.88.082002,PhysRevD.74.123522,navarro2010diversity,Navarro:1996gj,bahcall}.

The full data set is partitioned into the four energy-dispersion event types, \texttt{EDISP0} to \texttt{EDISP3}, corresponding to increasing quality of the energy reconstruction. The energy range is divided into 64 bins per decade, equally spaced on a logarithmic scale. The line and box searches are performed between $1\,\unit{GeV}$ and $1\,\unit{TeV}$, scanning 32 reference energies per decade.
The window centered on a given energy $E_w$ (corresponding to the line energy or to the upper edge of the box) is defined as the interval $[E_w(1-w),E_w(1+w)]$, where $w$ determines the window half-width. We consider three window sizes, $w=0.40$, $0.50$, and $0.60$. These values are larger than the LAT energy resolution, which does not exceed $30\%$ even for the worst energy-dispersion class (\texttt{EDISP0}). Therefore, a gamma-ray line at energy $E_w$ would be entirely contained within the corresponding window, despite the smearing introduced by the finite energy resolution. Likewise, a box-like feature with its upper edge at $E_w$ would be smoothed by the detector response, but the upper edge would remain within the fit window centered at $E_w$. Energy windows with less than 10 photons are discarded because of insufficient statistics. This threshold is reached, for example, in R3 at energies around $300\,\unit{GeV}$. We find that the results are only weakly dependent on the choice of window size. Unless otherwise stated, the results presented in this work are obtained with $w=0.50$. Additional details are provided in the Supplemental Material.

Starting from the dataset $\mathcal{D}_{j}$ corresponding to the event type $j$ ($j$=\texttt{EDISP0} $\ldots$ \texttt{EDISP3}) in a given ROI and in a given energy window, we define the standard binned Poisson likelihood function: 

\begin{equation}
    \mathcal{L}_{j}(\boldsymbol{\theta},\boldsymbol{\eta}_{j} | \mathcal{D}_{j}) = \prod_k \frac{\mu_k^{n_k} e^{-\mu_k}}{n_k!},
\end{equation}
where the product runs over the energy bins, indexed by $k$, in the signal ROI and in the control region. The observed counts, $n_k=n_k(\mathcal{D}_{j})$, are given by the data, while the expected counts, $\mu_k=\mu_k(\boldsymbol{\theta},\boldsymbol{\eta}_{j})$, depend on the signal and background models, on the instrument response functions (\texttt{P8R3\_CLEAN\_V3::EDISP0 $\ldots$ P8R3\_CLEAN\_V3::EDISP3}) and on the exposure. Here we indicate with $\boldsymbol{\theta}$ the parameters of interest describing the spectral feature ($\boldsymbol{\theta}$ is the same for all datasets $\mathcal{D}_{j}$), while $\boldsymbol{\eta}_j$ represents the nuisance parameters associated with the dataset corresponding to the $j$-th event type. Following the standard approach for Poisson-distributed data, the fit is performed by maximizing the likelihood function. This is equivalent to maximizing the log-likelihood ratio with respect to the saturated model~\cite{ParticleDataGroup:2026aaa}, i.e. minimizing
\begin{math}
-2\ln\lambda =
2\sum_k
\left[
\mu_k-n_k+n_k\ln\left(\frac{n_k}{\mu_k}\right)
\right],
\end{math}
where the logarithmic term is set to zero for bins with $n_k=0$.
After performing individual fits, we define the joint likelihood function as
$
    \mathcal{L}(\boldsymbol{\theta})= \prod_j \mathcal{L}_j(\boldsymbol{\theta},\boldsymbol{\eta}_j| \mathcal{D}_j),
$
which is used to derive the final results. 

The photon flux $\Phi_{ROI,j}$ (in units of \unit{MeV^{-1} cm^{-2} s^{-1}}) in a given energy window of the signal ROI and for the $j$-th event type is modeled as $\Phi_{ROI,j}(E|\boldsymbol{\theta},\boldsymbol{\eta}_j) = \Phi_{bkg,j}(E|\boldsymbol{\eta}_{b,j}) + \Phi_{sig} (E|s)$, where the signal component corresponds either to a line-like or a box-like feature originated from DM and $s$ is the total flux from the feature. The background flux $\Phi_{bkg,j}(E|\boldsymbol{\eta}_{b,j})$ includes a smooth component and a possible spurious spectral feature, $\Phi_{bkg,j}(E|\boldsymbol{\eta}_{b,j})=\Phi_{bkg,smooth,j}(E|\boldsymbol{\eta}_{smooth,j}) + \Phi_{bkg,feat,j}(E|b_j)$. In the case of line-like features, the flux is modeled with a Dirac delta function,  i.e. $\Phi_{sig,line} = s \delta(E - E_{line})$ and $\Phi_{bkg,line,j}(E|b_j) = b_j  \delta(E - E_{line})$. For box-like features, the flux is modeled as a uniform distribution between the box edges, i.e.  $\Phi_{sig,box} = s \Theta(E - E_{-})\, \Theta(E_{+} - E)/(E_{+} - E_{-} )$ and $\Phi_{bkg,box,j} = b_j \Theta(E - E_{-})\, \Theta(E_{+} - E)/(E_{+} - E_{-} )$ where $\Theta$ is the Heaviside step function.

The parameter of interest is the flux of the DM-induced feature, i.e. $\boldsymbol{\theta}=s$. The nuisance parameters include the flux $b_j$ of the spurious feature and the parameters describing the smooth background component, i.e. $\boldsymbol{\eta}_j=(b_j, \boldsymbol{\eta}_{smooth,j})$. While the signal flux $s$ is restricted to non-negative values, the nuisance parameter $b$ is allowed to take either positive or negative values, thereby accounting for possible systematic mismodeling that could produce excesses or deficits with respect to the smooth background expectation. The photon flux in the Galactic Plane control region is modeled in a similar way, i.e., $\Phi_{GP,j}(E|\boldsymbol{\eta}_{GP,j})=\Phi_{GP,smooth,j}(E|\boldsymbol{\eta}_{GP,smooth,j}) + \Phi_{GP,feat,j}(E|b_j)$ where the same nuisance parameter $b_j$ is used to describe the spurious spectral feature as in the signal ROI. The control region data therefore provide auxiliary constraints on the parameters $b_j$, which are profiled simultaneously with the signal parameter $s$ in the combined likelihood fit.
The smooth background components are modeled with a power law {PL), $\Phi_{smooth}=k (E/E_w)^{-\gamma}$, above $10\,\unit{GeV}$ or with a log-parabola, $\Phi_{smooth}=k (E/E_w)^{-(\gamma+\beta log(E/E_w))}$ below $10\,\unit{GeV}$. The latter provides sufficient flexibility to account for the intrinsic curvature of the Galactic gamma-ray emission at low energies. We also implemented the LP model for the smooth components above 10 GeV and we found that the results are unchanged with respect to the PL model.

For each event type $j$, the expected number of counts in the reconstructed-energy bin $k$ is
$\mu_{j,k}(\boldsymbol{\theta},\boldsymbol{\eta}_j)
=
\int_{E'_k}^{E'_{k+1}} dE'
\int dE \,
\Phi(E|\boldsymbol{\theta},\boldsymbol{\eta}_j)
\,\mathcal{E}_j(E)\,
\mathcal{R}_j(E'|E)$, where $E$ and $E'$ denote the true and reconstructed photon energies, respectively, $\mathcal{E}_j(E)$ and $\mathcal{R}_j(E'|E)$ are the exposure (in units of $cm^2 s$) and energy-dispersion functions corresponding to the event type $j$. The latter accounts for the finite energy resolution of the LAT and satisfies the normalization condition $\int dE' \, \mathcal{R}(E'|E)=1$. For a monochromatic signal, the energy-dispersion function spreads the photons over several reconstructed-energy bins, while for a box-like signal it smooths the sharp spectral edges.

\begin{figure}[!t]
\centering
\includegraphics[width=1\columnwidth]{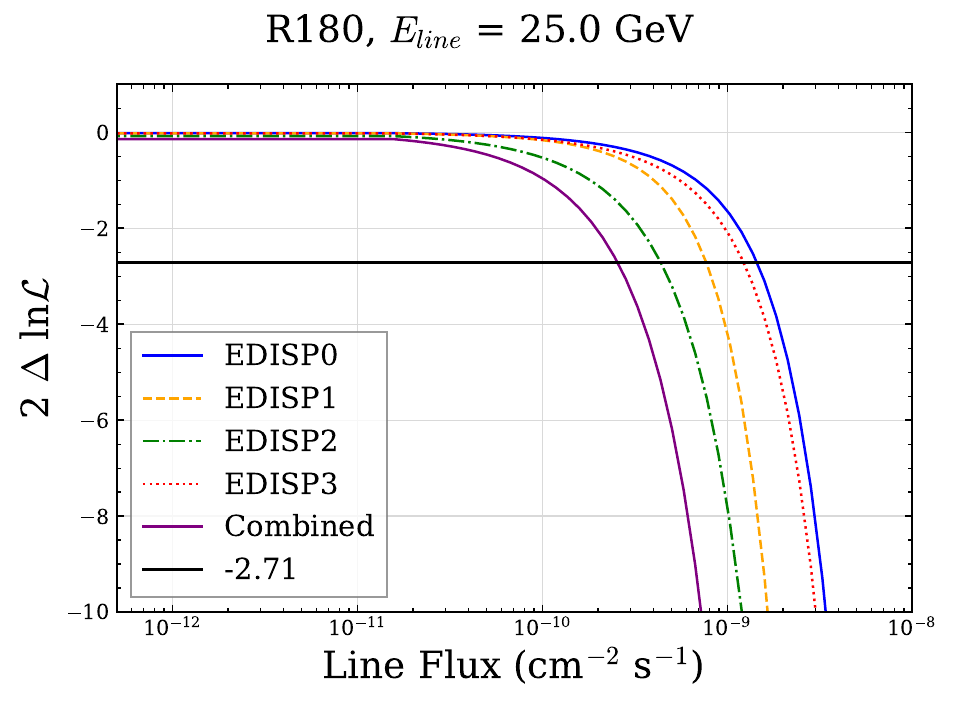}
\caption{
Profile-likelihood curves of $2\Delta\ln\mathcal{L}$ as a function of the line flux for the energy window centered at $E_{\rm line}=25\,\unit{GeV}$ in R180. Results are shown for the individual \texttt{EDISP} event types and for their combination. The 95\% CL upper limits correspond to the intersections with the horizontal black line at $-2.71$. Owing to the combination of the four event types, the purple curve decreases more rapidly, resulting in a stronger upper limit on the line intensity.}
\label{fig:llhsingle}
\end{figure}

This approach differs from that of Ref.~\cite{Ackermann_2015} in three important aspects. First, the control region data are incorporated directly into the likelihood function, allowing the nuisance parameters associated with spurious spectral features to be constrained simultaneously with the signal parameter. Second, the smooth background component is modeled with a log-parabola below $10\,\unit{GeV}$ instead of a simple power law, thereby accounting for the intrinsic curvature of the Galactic diffuse emission spectrum. Third, unlike in Ref.~\cite{Ackermann_2015}, where the smooth component was modeled directly in the reconstructed energy space, in the present analysis we evaluate the expected counts by folding the complete flux model with the exposure and energy-dispersion functions. This treatment naturally accounts for migration effects caused by the finite LAT energy resolution.
These improvements provide a more accurate description of the data and substantially enhance the sensitivity to spectral features at low energies.

\begin{figure*}[!th]
\centering
\includegraphics[scale=0.9]{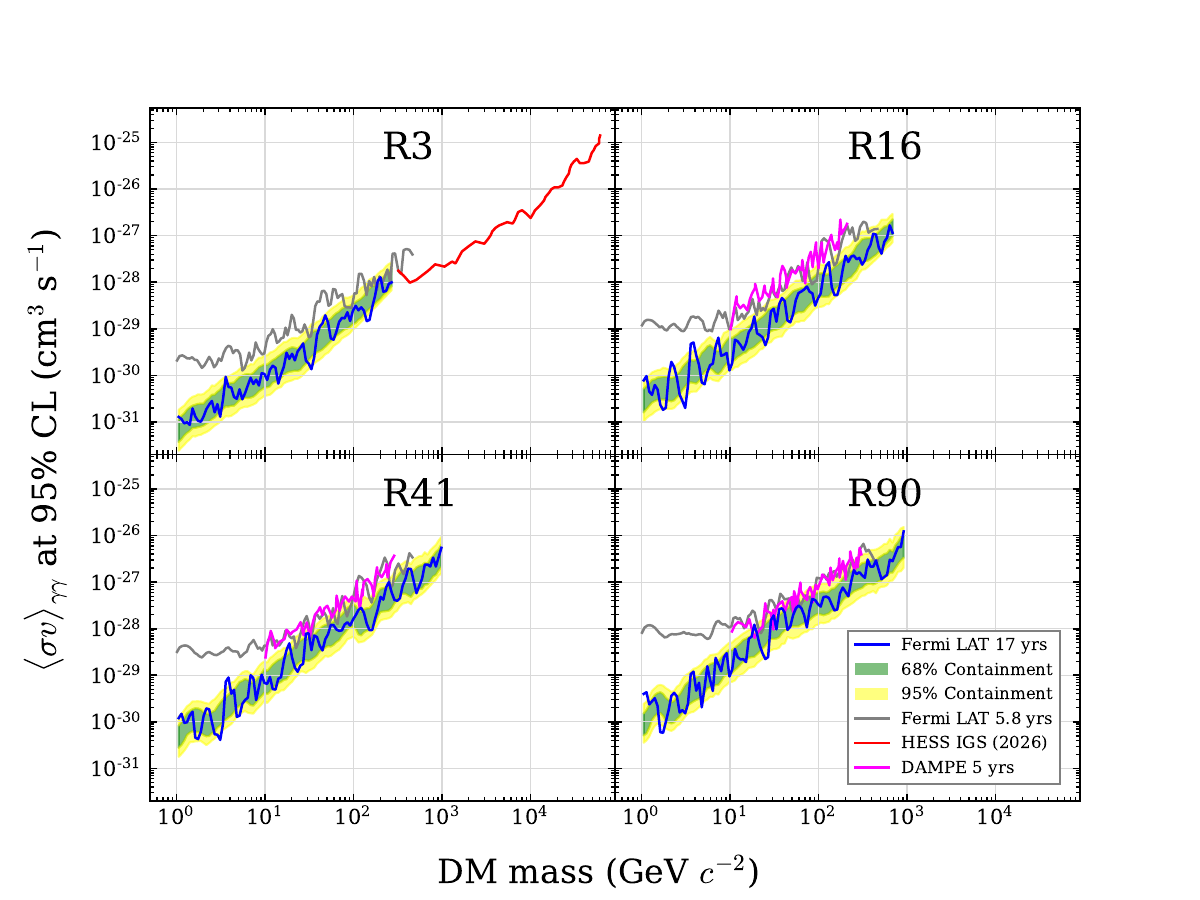}
\caption{Upper limits at $95\%$ CL on the velocity-averaged annihilation cross section as a function of the DM mass derived from the upper limits on the line intensity in R3, R16, R41 and R90.  The green and yellow bands indicate the $68\%$ and $95\%$ expected containment bands derived from 1000 background-only Monte Carlo simulations. The grey lines indicate the limits in Ref.~\cite{Ackermann_2015}; the magenta lines indicate the limits obtained by the DAMPE Collaboration with a 5-years dataset and reported in Ref.~\cite{LIANG2022679} with ROIs of similar aperture ($R16$, $R40$, $R86$, $R150)$; the red line indicates the recent limits obtained from the Inner Galaxy Survey (IGS) performed by the H.E.S.S. Collaboration~\cite{HESS:2026ila}. 
}
\label{fig:sigmabp}
\end{figure*}

For each energy window and event type, the best-fit model parameters are determined by maximizing the likelihood function with the \texttt{MINUIT}~\cite{James:1975dr} minimization package. The profile likelihood function of the signal parameter $s$ is then obtained with the \texttt{MINOS} algorithm by scanning fixed values of $s$ (including $s=0$) and re-optimizing all nuisance parameters at each scan point. The combined profile log-likelihood function is then obtained by summing the log-likelihood profiles of the four event types, and is used to derive confidence intervals, upper limits, and local significances.

The null hypothesis, $H_0$, corresponds to the absence of a spectral feature and is obtained by setting the signal flux to zero, i.e. $s=0$. The alternative hypothesis, $H_1$, includes a non-zero signal contribution, $s>0$. The local significance of a spectral feature is quantified through the test statistic
$
TS_{\rm local} = -2 \ln
\frac{\mathcal{L}_{\rm prof}(s=0)}
     {\mathcal{L}_{\rm prof}(\hat{s})},
$
where $\hat{s}$ is the best-fit signal intensity. 
In the asymptotic regime, the local significance can be approximated as $\sigma_{\rm local}\simeq \sqrt{TS_{\rm local}}$. Since the energy windows are overlapping, the searches performed in a given ROI and in different windows are correlated. We have therefore implemented a statistical method to evaluate the global significance of the results~\cite{PhysRevD.88.082002,mazziotta2020}} based on the distribution of the maximum local TS obtained from background-only pseudo-experiments over all scanned energies in each ROI. Full details on the method are given in the Supplemental Material.
If a feature is found to be insignificant, upper limits on the signal intensity are derived from the profile-likelihood function. The 95\% confidence level upper limit, $s_{95}$, is defined by $2 \Delta \ln \mathcal{L} = 2\ln \frac{\mathcal{L}_{\rm prof}(s_{95})} {\mathcal{L}_{\rm prof}(\hat{s})} = - 2.71$. 
Figure~\ref{fig:llhsingle} illustrates the derivation of the 95\% CL upper limit on the line-signal flux. As an example, we show the profile-likelihood curves of $2\Delta\ln\mathcal{L}$ as a function of the line flux $s$ for the energy window centered at $25\,\unit{GeV}$ in R180. The curves are shown separately for the four individual \texttt{EDISP} event types and for their combination. For each value of $s$, the nuisance parameters are re-optimized and the resulting profile likelihood is evaluated.
No significant line signal is observed in this example. Nevertheless, the combined profile-likelihood curve decreases more steeply than the curves obtained for the individual event types, yielding a stronger constraint on the line flux.

\section{Results and conclusions} 

No globally or locally statistically significant spectral features are observed in any ROI. We therefore derive 95\% CL upper limits on the flux of line-like and box-like features. 
These limits are reported in the Supplemental Material and, in the case of line-like features, they roughly scale as $E^{-0.75}$ for all the ROIs, while in the case of box-like features they roughly scale as $E^ {-0.85}$. This result is consistent with the hypothesis that possible features can be originated by statistical fluctuations in the diffuse gamma-ray background. In fact, at high energies, the photon count energy spectra exhibit a power-law behavior, i.e. $dN/dE \propto E^{-\alpha}$ with $\alpha \approx 2.5$. The observed photon counts in any window
are therefore proportional to $E^{1-\alpha}$, i.e. $N \propto E^{-1.5}$, and the associated statistical fluctuations are $\sqrt{N} \propto E^{-0.75}$. Since at energies above $1\unit{GeV}$ the LAT exposure is independent of energy, the statistical fluctuations on the gamma-ray flux exhibit the same energy dependence as those on the photon counts.

The limits on the feature fluxes can be translated  into constraints on DM annihilation and decay scenarios. For annihilations of self-conjugate DM particles (e.g. Majorana fermions), we assume that the monochromatic gamma-ray flux from the process $\chi\chi\rightarrow\gamma\gamma$ in a given ROI is $\Phi = \frac{1}{4\pi} \frac{\langle \sigma v \rangle}{2 m_\chi^2} J_{\rm ann}$, where $\langle \sigma v \rangle$ is the velocity-averaged DM annihilation cross section, $J_{\rm ann}$ is the annihilation $J$-factor and $m_\chi=E_{\rm line}$ is the DM mass. Similarly, for the DM decay channel $\chi\rightarrow\gamma\nu$, the monochromatic flux is $\Phi = \frac{1}{4\pi} \frac{1}{\tau m_\chi} J_{\rm dec}$, where $\tau$ is the DM lifetime, $J_{\rm dec}$ is the decay $J$-factor and $m_\chi= 2 E_{\rm line}$ is the DM mass. Here the J-factors $J_{\rm ann}$ and $J_{\rm dec}$ are the line-of-sight integrals of the squared and linear DM density, respectively, evaluated by integrating over the solid angle of the ROI. Limits on the spectral line fluxes are converted into constraints on $\langle \sigma v \rangle$ and $\tau$ using the same annihilation and decay $J$-factors adopted in  previous Fermi-LAT analyses to search for DM lines~\cite{PhysRevD.88.082002}, and also reported in the Supplemental Material.

\begin{figure}[!th]
\centering
\includegraphics[scale=0.45]{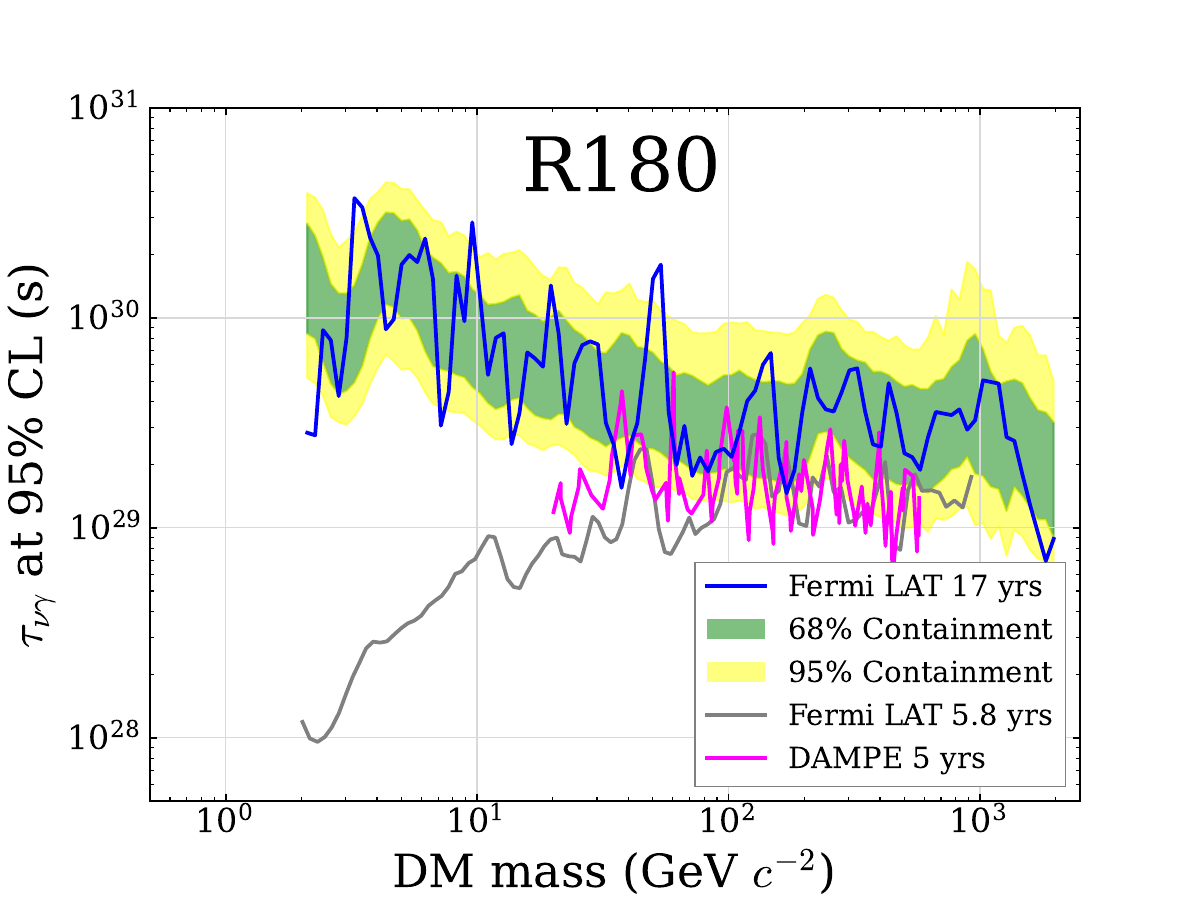}
\caption{Lower limit at $95\%$ CL on the DM decay time as a function of the DM mass derived from the upper limits on the line intensity in R180. Color lines have the same meaning as in Fig.~\ref{fig:sigmabp}.}
\label{fig:taubp}
\end{figure}

Figures~\ref{fig:sigmabp} and~\ref{fig:taubp} show the upper limits at $95\%$ confidence level on the annihilation cross section in the channel $\gamma \gamma$ and the lower limits at $95\%$ confidence level on the lifetime for the channel $\nu \gamma$, respectively, as a function of the DM mass. The upper limits on $\langle \sigma v \rangle$ obtained in the present analysis scale approximately as $m_\chi^{1.25}$, while the lower limits on $\tau_{\nu\gamma}$ scale as $m_\chi^{-0.25}$. The constraints on the velocity-averaged annihilation cross section for the process $\chi\chi\rightarrow\gamma\gamma$ lie significantly below the canonical thermal-relic cross section ($\langle \sigma v \rangle \sim 10^{-26}\unit{cm^3/s}$) over a wide DM mass range, while those on the DM lifetimes for the process $\chi\rightarrow\gamma\nu$ are above $\sim 10^{29} \div 10^{30}\,\unit{s}$. 
The figures also show the constraints obtained by the DAMPE experiment~\cite{LIANG2022679}, derived using similar ROIs and the same DM density profiles, together with the recent H.E.S.S. upper limits on $\langle \sigma v \rangle$ evaluated from observations of the inner Galactic region~\cite{HESS:2026ila}. The DAMPE limits cover the mass range from 10 \unit{GeV} to a few hundred GeV for R16, R41, and R90, while no constraints are available for R3. The constraints obtained in this work are consistently stronger in the common mass range. The H.E.S.S. constraints on the velocity-averaged annihilation cross section probe DM masses from 300 \unit{GeV} to 70 \unit{TeV}, extending well beyond the LAT energy range. Although they are derived from a different target region and assuming a slightly different DM density profile, their dependence on the DM mass is close to the one found in the present analysis, exhibiting a similar scaling with the DM mass.

\begin{figure*}[!ht]
\centering
\includegraphics[scale=0.8]{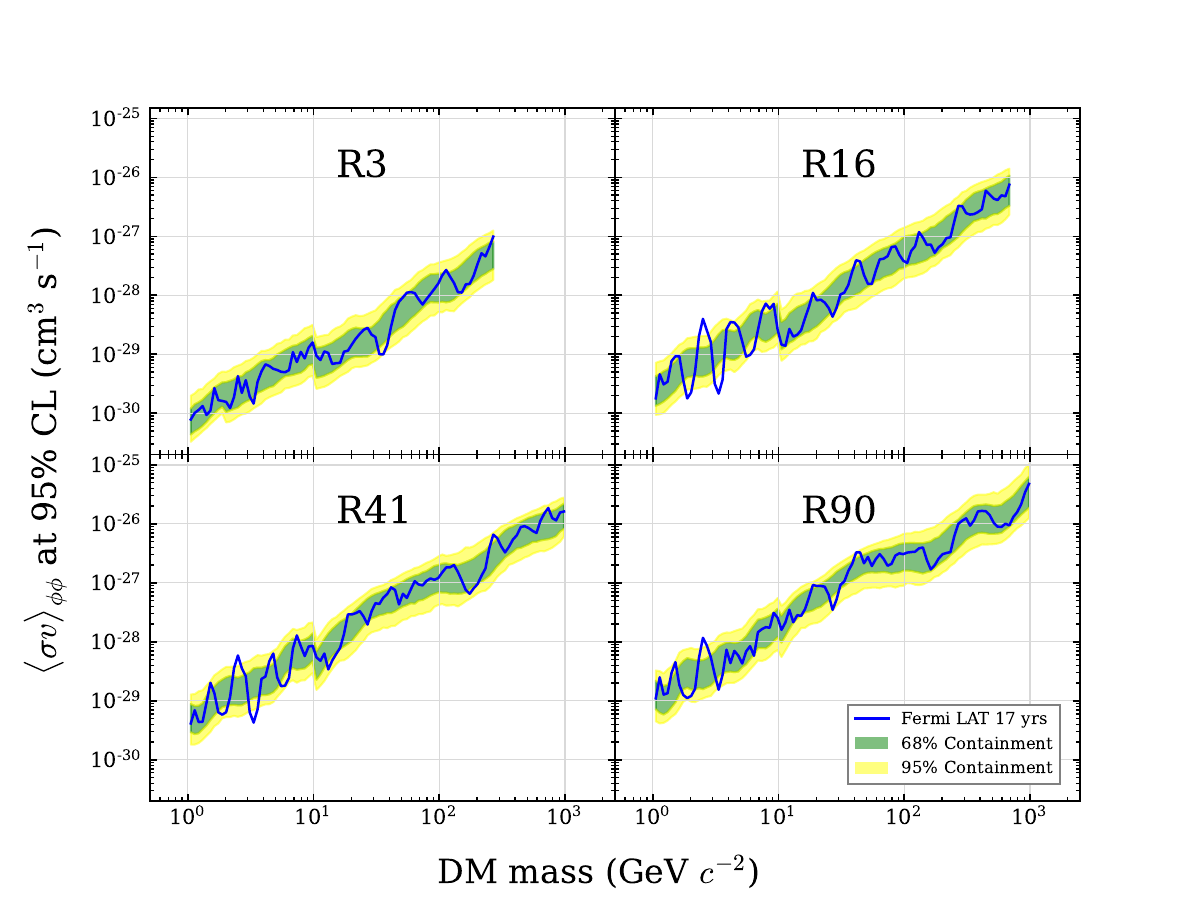}
\caption{Upper limits at $95\%$ CL on the velocity-averaged annihilation cross section as a function of the DM mass derived from the upper limits on the box intensities in  R3, R16, R41 and R90. Color lines have the same meaning as in Fig.\ref{fig:sigmabp}.}
\label{fig:sigmabox}
\end{figure*}

A notable feature of the current LAT results is that the limits exhibit an approximate power-law dependence on the DM mass across the full LAT energy range. This contrasts with the behavior observed in Ref.~\cite{Ackermann_2015}, where the limits became nearly independent of DM mass below $\sim10$ \unit{GeV}. The low-energy flattening of the previous limits suggests that the sensitivity was largely limited by systematic uncertainties. By incorporating systematic effects directly into the likelihood framework and improving the modeling of the smooth background component, the present analysis substantially reduces their impact and restores the  
scaling behavior. Above a few tens of GeV, where statistical uncertainties dominate, the observed improvement is mainly attributable to the larger statistics of the LAT data set.

In the scenario of DM annihilation into two metastable scalar mediators, we consider the limit $m_\phi \ll m_\chi$. In this case, the signal flux associated with a box-like feature is modeled as $\Phi_{sig, box} = s \Theta(E_{box}-E)/E_{box}$ where $E_{\rm box}$ is the upper edge of the box feature and corresponds to the DM mass. Similarly, the nuisance component used to account for possible spurious box-like features is modeled as $\Phi_{bkg, box} = b \Theta(E_{box}-E)/E_{box}$.
The corresponding limits on the annihilation cross section are derived from $\Phi = \frac{1}{4\pi} \frac{\langle \sigma v \rangle}{2m_\chi^2} N_{\gamma} J_{\rm eff}$, with $N_\gamma=4$ for the $\chi\chi\rightarrow\phi\phi\rightarrow4\gamma$ channel. Here $J_{\rm eff}$ is an effective $J$-factor that accounts for the displacement between the DM annihilation point and the mediator decay point~\cite{Alejandro_Ibarra_2012}. Assuming that the photons are emitted along the direction of motion of the parent mediator, the effective $J$-factor can be written as $J_{\rm{eff}}(\Delta\Omega) = \int_{\Delta\Omega} d\Omega \int_0^\infty ds\, \rho^2(s) \left[ 1 - e^{-s/l_d} \right]$,
where $l_d$ is the mediator decay length. In the limit of prompt mediator decays ($l_d\rightarrow 0$), the effective $J$-factor reduces to the conventional annihilation factor, $J_{\rm ann}$. Since only this regime is considered in the present work, the same $J$-factors adopted for the line search analysis are used to derive limits on $\langle\sigma v\rangle$.
Figure~\ref{fig:sigmabox} shows the derived limits on the annihilation cross section for the box-like scenario $\chi\chi\rightarrow\phi\phi\rightarrow4\gamma$ considered in this work. As in the case of monochromatic lines, the resulting constraints lie well below the canonical thermal-relic cross section over a broad range of DM masses and represent the first limits obtained from a search for box-like spectral features in the Galactic halo with the Fermi-LAT data.

In this work we have searched for possible line-like and box-like gamma-ray spectral features in nearly seventeen years of Fermi-LAT observations of the Galactic halo. No statistically significant evidence for a spectral feature is found in any of the investigated ROIs. The present analysis introduces several methodological improvements with respect to previous Fermi-LAT searches, including a likelihood framework that directly incorporates information from a control region to constrain systematic uncertainties, an improved description of the smooth background component at low energies, and a consistent treatment of energy dispersion in the calculation of the expected counts. These developments substantially enhance the sensitivity of the search, particularly below 10 GeV. We have derived the most stringent Fermi-LAT constraints to date on DM annihilation and decay into monochromatic gamma rays over a broad mass range. 
Relative to previous analyses, the largest improvement is observed at low masses, where systematic uncertainties previously limited the sensitivity, while at higher masses the gain is primarily driven by the increased LAT exposure. For the first time, we also evaluated the constraints on possible box-like spectral features from DM annihilation into intermediate scalar mediators in the Galactic halo. These results extend the range of DM scenarios that can be probed with gamma-ray observations and further restrict the viable parameter space of particle DM models.
The limits on the annihilation cross section obtained in this work refer to the case of velocity-independent (s-wave) annihilation. For p-wave scenarios, assuming a characteristic Galactic-halo dark-matter velocity $v/c\sim10^{-3}$, the present-day annihilation rate is suppressed by a factor $(v/c)^2\sim10^{-6}$, leading to substantially weaker indirect detection constraints.


\section*{Acknowledgments} 
The Fermi-LAT Collaboration acknowledges support for LAT development, operation and data analysis from NASA and DOE (United States), CEA/Irfu and IN2P3/CNRS (France), ASI and INFN (Italy), MEXT, KEK, and JAXA (Japan), and the K.A.~Wallenberg Foundation, the Swedish Research Council and the National Space Board (Sweden). Science analysis support in the operations phase from INAF (Italy) and CNES (France) is also gratefully acknowledged. This work is performed in part under DOE Contract DE-AC02-76SF00515.

\bibliography{LATPhotonLineBox.bib}

\end{document}